\documentclass[journal]{IEEEtran}

\usepackage[T1]{fontenc}
\usepackage[utf8]{inputenc}
\usepackage{cite}
\usepackage{xcolor}
\usepackage{adjustbox}
\usepackage{graphicx}
\usepackage{amsmath,amssymb,amsfonts}
\usepackage[caption=false]{subfig}
\usepackage{booktabs}
\usepackage{makecell}
\usepackage{hyperref}

\hypersetup{
  colorlinks=true,
  linkcolor=blue,
  citecolor=blue,
  urlcolor=blue
}
\begin{document}

\title{A proof-of-concept simulation study of detector-scattered coincidences for attenuation map estimation in plastic scintillator PET}

\author{Satyam~Tiwari\textsuperscript{1,2,3},
Sushil~Sharma\textsuperscript{1,2,3},
Ermias Yitayew~Beyene\textsuperscript{1,2,3},
Neha~Chug\textsuperscript{1,2,3},
Eryk~Czerwiński\textsuperscript{1,2,3},
Catalina~Curceanu\textsuperscript{4},
Manish~Das\textsuperscript{1,2,3},
Kavya Valsan~Eliyan\textsuperscript{1,2,3},
Sharareh~Jalali\textsuperscript{1,2,3},
Krzysztof~Kacprzak\textsuperscript{1,2,3},
Tevfik~Kaplanoglu\textsuperscript{1,2,3},
{\L}ukasz~Kap{\l}on\textsuperscript{1,2,3},
Kamila~Kasperska\textsuperscript{1,2,3},
Aleksander~Khreptak\textsuperscript{1,2,3},
Grzegorz~Korcyl\textsuperscript{1,2,3},
Tomasz~Kozik\textsuperscript{1,2,3},
Karol~Kubat\textsuperscript{1,2,3},
Deepak~Kumar\textsuperscript{1,2,3},
Sumit Kumar~Kundu\textsuperscript{1,2,3},
Edward~Lisowski\textsuperscript{6},
Filip~Lisowski\textsuperscript{6},
Justyna~Mędrala-Sowa\textsuperscript{1,2,3},
Simbarashe~Moyo\textsuperscript{1,2,3},
Wiktor~Mryka\textsuperscript{1,2,3},
Szymon~Niedźwiecki\textsuperscript{1,2,3},
Piyush~Pandey\textsuperscript{1,2,3},
Anand~Pandey\textsuperscript{1,2,3},
Alessio~Porcelli\textsuperscript{1,2,3,7},
Bart{\l}omiej~Rachwa{\l}\textsuperscript{5},
Martin~Rädler\textsuperscript{1,2,3},
Magdalena~Skurzok\textsuperscript{1,2,3},
Tomasz~Szumlak\textsuperscript{5},
Pooja~Tanty\textsuperscript{1,2,3},
Keyvan Tayefi~Ardebili\textsuperscript{1,2,3},
Anoop Kunimmal~Venadan\textsuperscript{1,2,3},
Ewa Łucja~Stępień\textsuperscript{1,2,3}, and
Pawe{\l}~Moskal\textsuperscript{1,2,3}%
\thanks{This work was supported by the National Science Centre of Poland through grants MAESTRO no. 2021/42/A/ST2/00423, OPUS no. 2021/43/B/ST2/02150, OPUS24+LAP no. 2022/47/I/NZ7/03112, and SONATA no. 2023/50/E/ST2/00574; the Ministry of Science and Higher Education through grants no. IAL/SP/596235/2023 and SPUB/SP/627733/2025; and the SciMat and qLife Priority Research Areas budget under the program Excellence Initiative~-- Research University at Jagiellonian University. We acknowledge support from the European Union within the Horizon Europe Framework Programme (ERC Advanced Grant POSITRONIUM no. 101199807). We acknowledge the Polish high-performance computing infrastructure PLGrid (HPC Center: ACK Cyfronet AGH) for providing computer facilities and support within computational grant no. PLG/2026/020149. This work did not involve human subjects or animals in its research.}%
\thanks{\textsuperscript{1}Faculty of Physics, Astronomy and Applied Computer Science, Jagiellonian University, S. Łojasiewicza 11, 30-348 Kraków, Poland; \textsuperscript{2}Total-Body Jagiellonian-PET Laboratory, Jagiellonian University, Poland; \textsuperscript{3}Center for Theranostics, Jagiellonian University, 31-034 Kraków, Poland; \textsuperscript{4}Laboratori Nazionali di Frascati, INFN, Via E. Fermi 40, 00044 Frascati, Italy; \textsuperscript{5}AGH University of Krakow, 30-059 Kraków, Poland; \textsuperscript{6}Faculty of Mechanical Engineering, PK Krakow University of Technology, al. Jana Pawła II 37, 31-864 Kraków, Poland; \textsuperscript{7}Center of Astronomical Research, Technology, Education, and Outreach, University of Antofagasta, Avda. U. de Antofagasta 02800, 1240000 Antofagasta, Chile.}%
\thanks{Corresponding author: S.~Tiwari (e-mail: satyam.tiwari@doctoral.uj.edu.pl).}}

\markboth{IEEE Transactions on Radiation and Plasma Medical Sciences}%
{Tiwari \MakeLowercase{\textit{et al.}}: Detector-scattered coincidences for attenuation map estimation in plastic scintillator PET}

\bstctlcite{IEEEexample:BSTcontrol}
\maketitle

\begin{abstract}
Quantitative positron emission tomography (PET) requires attenuation correction, which in clinical practice relies on a computed tomography (CT) scan that adds radiation dose and must be converted to 511~keV. In plastic scintillators, Compton scattering is the dominant interaction at 511~keV, and inter-detector scatter events (DS-Coincidences), conventionally suppressed as noise, make up an estimated 50\% of the detected prompt coincidences in the Modular Jagiellonian PET scanner. Those photons that cross the patient between their two interactions carry line-integral attenuation information. We propose to use them as a transmission-like source. A simplified (2D) Monte Carlo model of a plastic scintillator ring was benchmarked against a full-physics simulation and used to simulate 100~million annihilations for each of four activity distributions in a phantom with four inserts in air (attenuation coefficients 0.6 to 1.2 times that of water). Attenuation maps were reconstructed by filtered back-projection and converted to 511~keV with a scaling factor computed from tabulated cross-sections, without ground truth, and an empirical background offset. The mean line integrals of the model agreed with the full simulation within 1\%. The reconstructed values were linearly related to the true coefficients (coefficient of determination above 0.998), and the calibrated coefficients were 91\% to 96\% of the true values. All inserts were distinguishable from air (contrast-to-noise ratio 7.3 to 16.4), with an edge blur of 3.0 to 3.2~cm. Attenuation map estimation from detector-scattered coincidences is therefore feasible under idealized conditions; three-dimensional geometry, object scatter and source-dependent illumination (photon flux) must be addressed before clinical testing.
\end{abstract}

\begin{IEEEkeywords}
Attenuation correction, DS-Coincidences, Jagiellonian positron emission tomograph (J-PET), plastic scintillators, positron emission tomography (PET).
\end{IEEEkeywords}

\section{Introduction}\label{sec:introduction}

\IEEEPARstart{Q}{uantitative} positron emission tomography (PET) depends on attenuation correction (AC), without which the activity concentration is underestimated, with the largest error in deep anatomical structures \cite{Zaidi2003}. PET/CT derives the attenuation map from a computed tomography (CT) scan; PET/MRI relies on atlas-based methods or on segmentation of dedicated MR sequences \cite{Mehranian2015, Ladefoged2017}. CT-based AC has four main drawbacks. First, CT measures attenuation at 30--140~keV, where the photoelectric cross-section scales as either $Z^{3}$ or $Z^{4}$ with the atomic number $Z$, so the CT numbers must be converted to 511~keV with a bilinear scaling \cite{Carney1998}; contrast agents and metal are scaled as bone and their attenuation is overestimated \cite{Carney2006, Blodgett2011}. Second, the CT contributes most of the dose in diagnostic whole-body protocols (total effective dose 13.5 to 32.2~mSv, depending on the CT protocol \cite{Huang2009}), which is a concern for pediatric patients \cite{Xia2012, Ahren2024} and for repeated imaging in radiotheranostics \cite{Capala2021, SjogreenGleisner2022}. Third, the CT is acquired in seconds and the PET over minutes, which causes respiratory misalignment: CT and PET were misaligned at the diaphragm in 50 of 100 patients, and by more than 2~cm in 34 \cite{Pan2005}, and cold artifacts at the lung--diaphragm interface were observed in 84\% of the scans in another series \cite{Osman2003}. Fourth, metal implants cause beam-hardening artifacts that propagate into the PET image \cite{Blodgett2011}.

Data-driven methods derive the attenuation map from the PET acquisition itself, without additional hardware and with inherent alignment \cite{Berker2016}. Deep-learning synthetic CT \cite{Ma2024, Hu2024, Sanaat2024} predicts the map rather than measuring it, so its accuracy is not guaranteed for unusual anatomy, implants or new tracers. Maximum Likelihood Activity and Attenuation (MLAA) reconstruction \cite{Nuyts1999}, in which time-of-flight (TOF) information suppresses cross-talk and fixes the global scale \cite{Defrise2012, Rezaei2018, Maldonado2020}, obtains attenuation information only along lines that contain activity. The natural radioactivity of LSO crystals can serve as a built-in transmission source, but its low count rate (order of a few thousand counts per second) requires long acquisitions \cite{Rothfuss2025}.

\begin{figure}[!t]
  \centering
  \subfloat[Modular J-PET prototype.\label{fig:modular_jpet}]{%
    \includegraphics[width=0.40\columnwidth]{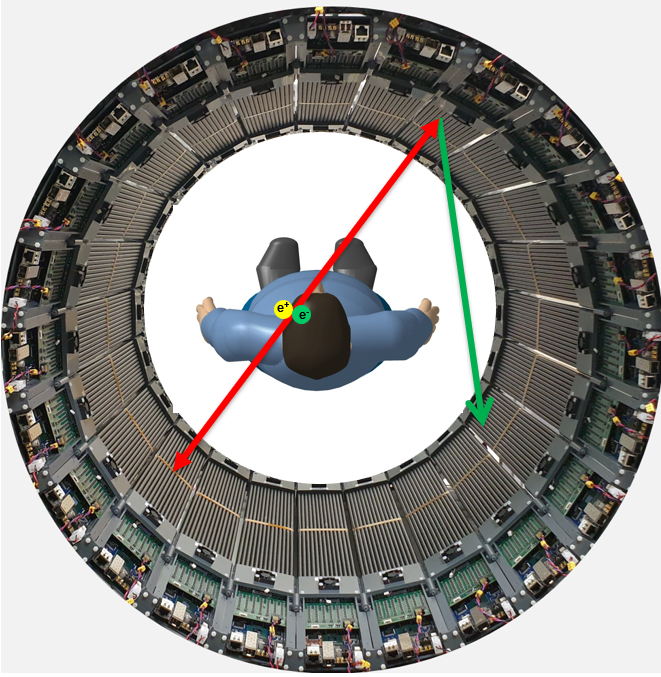}%
  }\hspace{0.05\columnwidth}%
  \subfloat[True LOR and DS-LOR.\label{fig:dslors}]{%
    \includegraphics[width=0.38\columnwidth]{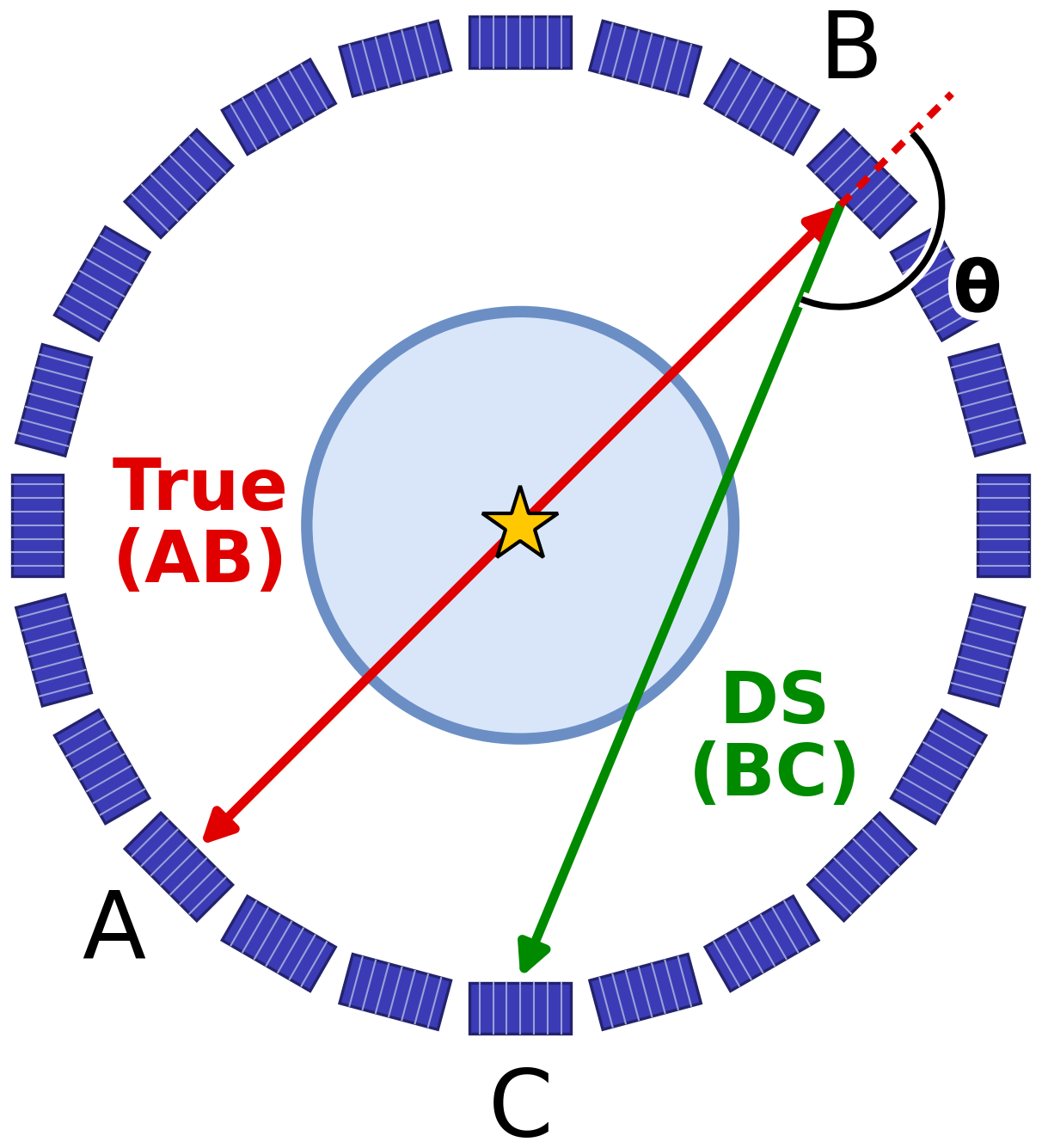}%
  }
  \caption{Modular J-PET and detector-scattered lines of response. (a)~Modular J-PET prototype \cite{Moskal2024brain, Moskal2024vision}; red: two annihilation photons, green: a detector-scattered photon. (b)~True coincidence ($AB$) and DS-LOR ($BC$). The photon scatters in detector $B$ at angle $\theta$, crosses the field of view and is detected in detector $C$. The DS-LOR is formed by the scattered photon alone; photon $A$ need not be detected.}
  \label{fig:jpet_and_dslors}
\end{figure}

The Jagiellonian Positron Emission Tomograph (J-PET) is based on plastic scintillators instead of inorganic crystals \cite{Moskal2014, Niedzwiecki2017, moskal_prospects_2020, kacprzak_methodology_2026}; combined with a triggerless data acquisition (DAQ) system \cite{Korcyl2018}, this architecture enables multi-photon coincidence reconstruction for fundamental symmetry tests, positronium imaging, and the recovery of detector-scattered events \cite{Moskal2016, Moskal2021, das_first_2026, Moskal2026}. Because of the low effective atomic number of plastic, Compton scattering dominates over photoelectric absorption \cite{Knoll2010, moskal_simulating_2021}. In our earlier GATE-based study of the Modular J-PET, detector-scattered (DS) coincidences were estimated to make up 50\% of the detected prompt coincidences \cite{Tiwari2025}; they are the dominant source of mispositioned events \cite{das_development_2024} and are conventionally suppressed. We propose to use them as a transmission-like source. A detector-scattered line of response (DS-LOR) is the straight line joining the first interaction point $B$ of an annihilation photon in one detector module to its second interaction point $C$ in another (Fig.~\ref{fig:jpet_and_dslors}). Because the scattered photon crosses the patient along $BC$, DS-LORs carry line-integral attenuation information, are acquired simultaneously with the emission data, and add no radiation dose.

Our previous study showed qualitatively that DS-LORs can be used to reconstruct attenuation ($\mu$) maps \cite{Tiwari2025}; the present work is a quantitative evaluation. We (1) build a simplified (2D) Monte Carlo model that isolates detector-scattered coincidences and benchmark it against GATE \cite{Jan2004, Jan2011}; (2) measure the relationship between the reconstructed values and the true attenuation coefficients; and (3) calibrate the reconstructed values to 511~keV with a scaling factor derived from National Institute of Standards and Technology (NIST) cross-sections and an empirical background offset, and test this calibration on three further activity distributions. Compared with a full simulation, the dedicated model gives direct control over each step of the DS-LOR chain and requires 4 to 5~min per $10^{8}$ annihilations on a single workstation. Additional methods and results are given in the supplementary material (items numbered with the prefix~S).

\section{Materials and methods}\label{sec:methods}

To isolate the principle of the method from effects that do not depend on it, the simulations are deliberately idealized in four respects: photon transport is confined to the transaxial plane; object-scattered and random coincidences are excluded, so that the reconstructed attenuation reflects the method itself rather than an uncorrected background; the reference flux is a single global value derived from the sinogram itself, so that no separate blank scan is needed in this study; and the detector response is simplified (no energy threshold, positron range or non-collinearity). Transport is restricted to the transaxial plane because each DS-LOR and its attenuation factor are defined within the plane of the source and both interaction points; a 2D model therefore captures the full mechanism, and the extension to 3D changes the sampling, not the principle. Each of these choices removes a source of bias or variance that is independent of the proposed approach, and in practice most are handled by established corrections. Their implications for a full implementation are discussed in Section~\ref{sec:limitations}.

\subsection{Phantom and activity distributions}\label{sec:geometry}

The phantom consisted of four circular inserts of radius 8~cm in air, centered at $(\pm15, \pm15)$~cm, with linear attenuation coefficients at 511~keV of $\mu_{511} = 0.06$ (adipose), 0.08 (soft tissue), 0.10 (water/muscle) and 0.12~cm$^{-1}$ (spongy bone; for the ICRP~110 spongiosa composition \cite{ICRP110} this corresponds to a density of 1.27~g\,cm$^{-3}$). The inserts are separated in air so that each line crosses a single tissue and the air gives a zero reference for $b$. Four activity distributions were simulated (Fig.~\ref{fig:maps}, top row): a centered Gaussian ($\sigma = 8$~cm), used as baseline and to fit the empirical calibration models, and three test distributions, namely a uniform disc ($r = 8$~cm) at $(-10, 0)$~cm, an off-center Gaussian ($\sigma = 8$~cm) at $(10, 0)$~cm, and activity inside the inserts with relative concentrations of 2.0, 0.5, 1.0 and 4.0 (adipose, soft tissue, water/muscle, spongy bone). For each, $10^{8}$ annihilations were simulated.

\subsection{Monte Carlo model}\label{sec:physics}

Each annihilation emits two back-to-back 511~keV photons, which are tracked independently. At its first interaction in a detector $B$, a photon undergoes Compton scattering; the angle $\theta$ is sampled within the transaxial plane from the Klein--Nishina cross-section \cite{Knoll2010}, and the scattered energy is $E' = E_0/[1 + (E_0/m_ec^2)(1-\cos\theta)]$ with $E_0 = 511$~keV \cite{Compton1923}. A DS-LOR is accepted only if the scattered photon leaves $B$ toward the inside of the ring, crosses the field of view and interacts in a second detector $C$ on the opposite side; the other annihilation photon need not be detected. The acceptance probability is
\begin{equation}
P_{\mathrm{total}} = \exp\Big(-\sum_i \mu_i L_i\Big)\, P_B\, P_{\mathrm{esc}}\, P_C,
\label{eq:ptotal}
\end{equation}
where $\mu_i L_i$ are the attenuation line integrals through the inserts, with $\mu_i(511~\mathrm{keV})$ on the path from the source to $B$ and $\mu_i(E')$ on the path $BC$, $P_B$ and $P_C$ are the interaction probabilities in $B$ and $C$, and $P_{\mathrm{esc}}$ is the escape probability from $B$. Events are generated by rejection sampling.

The detector is a 2D (transaxial) model of the Modular J-PET \cite{moskal_prospects_2020, das_development_2024}: a ring of 312 EJ-230 plastic scintillator strips (24 modules of 13 strips, cross-section $6 \times 24$~mm$^2$, 24~mm radially), with an inner radius of $R_{\mathrm{det}} = 36.95$~cm, in which a 511~keV photon at normal incidence interacts with a probability of around 20\%. All probabilities use energy-dependent NIST XCOM coefficients \cite{Hubbell1995} and the actual oblique path lengths. Hits are assigned to the nearest strip center at mid-depth (pitch $2\pi \times 38.15~\mathrm{cm}/312 = 0.77$~cm), so parallax errors are included; no energy threshold is applied. The full model is given in Section~\mbox{S-I}.

\subsection{Benchmark against GATE}\label{sec:gate_validation}

The model was compared with a 3D GATE~10 simulation (OpenGATE v10.1.1) \cite{Jan2004, Jan2011, Sarrut2026} of the Modular J-PET (312 strips, axial length 50~cm, no energy threshold, Livermore polarized physics) for a water cylinder ($\mu_{511} = 0.096$~cm$^{-1}$, radius 15~cm) with a central point source. Monte Carlo truth was used to select pairs formed by the first two scintillator elements hit by one photon, in different modules and without Compton interaction in the phantom, in a central slice of 5~cm (axial midpoint), in which the line $BC$ is tilted by less than $11.3^\circ$ out of the transaxial plane ($\tan\alpha = |z_B - z_C|/d_{xy} < 0.2$, with $d_{xy}$ the transaxial distance, so that the path is at most 2\% longer than its transaxial projection) and in which, from Monte Carlo truth, the photon travels directly from $B$ to $C$ ($|d - c\,\Delta t| < 5$~mm, $d$: distance $BC$, $\Delta t$: time difference; 99\% of the pairs). Lines that do not pass through the field of view (30\% of the selected events) were removed, and the GATE hits were moved to the strip centers, as in the custom model. Both samples were matched to $1.42\times10^{5}$ DS-LORs and processed with the same pipeline; uncertainties were estimated by resampling each sample 100 times. This is a benchmark of the 2D model, not a validation against measured data. The line-integral profile is $-\ln(I(s)/I_{\mathrm{ref}})$, where $I(s)$ is the radial DS-LOR distribution and $I_{\mathrm{ref}}$ its mean at $18 < |s| < 30$~cm, outside the phantom; it is compared with $\bar{k}\,\mu_{\mathrm{water}}L(s)$, where $L(s)$ is the chord length and $\bar{k}$ the NIST scaling factor averaged over 170--255~keV. Details are given in Section~\mbox{S-II}.

\subsection{Reconstruction and calibration}\label{sec:reconstruction}

Each accepted DS-LOR, defined by its two detection points $(x_1,y_1)$ and $(x_2,y_2)$, was assigned the sinogram coordinates $(s,\phi)$, where $\phi$ is the angle of the normal to the line and $s$ the signed distance of the line from the scanner center:
\begin{equation}
  \phi = \operatorname{atan2}(y_2 - y_1,\, x_2 - x_1) + \frac{\pi}{2}, \qquad s = x_1\cos\phi + y_1\sin\phi,
  \label{eq:sphi}
\end{equation}
with $\phi$ reduced to $[0,\pi)$ (reversing the sign of $s$ when $\pi$ is subtracted). Lines with large $|s|$ are near-tangential and pass far from the center. All accepted DS-LORs were binned into a $200\times200$ sinogram ($s \in [-36.95, 36.95]$~cm, $\phi \in [0, \pi)$), which was smoothed with a Gaussian of $\sigma = 1.0$~cm (2.71 bins in both directions) and clamped to a floor of $10^{-2}$. The projections are $p(s,\phi) = -\ln(I/I_0)$, with the 99.5th percentile of the smoothed sinogram as the reference flux $I_0$. This flat-field choice is heuristic: the true unattenuated DS-LOR distribution depends on the activity distribution and the geometry. The resulting error appears as a non-zero level in air, which is absorbed by the offset $b$ of the calibration in Eq.~\eqref{eq:calibration}; this was tested with a simulated source-dependent blank scan (Section~\ref{sec:accuracy}). Merging the two directions of travel along a line is valid for the transmission term, because the attenuation along $BC$ does not depend on the direction. Images ($200\times200$ pixels of 0.37~cm) were reconstructed by filtered back-projection (FBP) with a Hann-windowed ramp filter and divided by the bin width to obtain cm$^{-1}$. The offset $b$ in Eq.~\eqref{eq:calibration} is the mean of the reconstructed air background at $r < 30$~cm, excluding $1.05\,r_{\text{insert}}$ around each insert. It is measured from the image itself and, being uniform, does not change the contrast between regions. Because the map corresponds to the reduced photon energy, it is calibrated to 511~keV by
\begin{equation}
  \mu_{\text{calibrated}} = \frac{\mu_{\text{measured}} - b}{k}.
  \label{eq:calibration}
\end{equation}

The energy scaling factor $k$ is not fitted to the data but computed from the NIST XCOM cross-sections of water \cite{Hubbell1995} as the mean over all $N$ accepted events,
\begin{equation}
  k = \frac{1}{N} \sum_{i=1}^{N} \frac{\mu_{\text{NIST}}(E'_i)}{\mu_{\text{NIST}}(511 \text{ keV})}.
  \label{eq:scaling}
\end{equation}
For radial incidence on $B$, only scattering angles of $90^\circ$ to $180^\circ$ lead across the field of view, which corresponds to $E' = 170.33$ to $255.50$~keV. This range contains 80.4\% to 96.2\% of the accepted events, depending on the activity distribution; obliquely incident photons can also cross the field of view after smaller scattering angles, with $E'$ up to 505~keV, and are included in $k$ (Section~\mbox{S-III}).

A single factor $k$ is sufficient if all tissues scale by the same ratio from $E'$ to 511~keV. For spongy bone and water, the ratios $R(E) = \mu(E)/\mu(511~\mathrm{keV})$ differ by 0.23 on average over the CT range (30--140~keV; maximum 1.78 at 30~keV), which is why CT requires a bilinear conversion \cite{Bai2003, Carney1998}, but by only 0.005 on average over 170.33--255.50~keV (maximum 0.009; Section~\mbox{S-IV}).

\subsection{Evaluation}\label{sec:evaluation}

The calibrated mean $\hat{\mu}_i$ of insert $i$ was measured on the unsmoothed map in a circular region of interest (ROI, $r \le 0.95\,r_{\text{insert}}$, 90\% of the insert area) and compared with the true value $\mu_i$ through the recovery $100\,\hat{\mu}_i/\mu_i$, and with air through $\mathrm{CNR}_{i,\mathrm{air}} = (\hat{\mu}_i - \hat{\mu}_{\mathrm{air}})/\sigma_{\mathrm{air}}$, where $\sigma_{\mathrm{air}}$ is the pixel standard deviation in the air ROI used for $b$. We also computed the full width at half maximum (FWHM) of an error-function fit to the insert edges (edge blur), the normalized root-mean-square error (NRMSE) and the structural similarity index (SSIM) \cite{Wang2004}. The full definitions are given in Section~\mbox{S-V}. The NIST-derived factor $k$ was compared with an empirical single-slope fit and a CT-style bilinear fit (breakpoint at water), both fitted to the centered Gaussian with known $\mu_i$ and applied to the three test distributions. Statistical uncertainties are standard deviations over 200 resamples of the accepted events, each reconstructed and calibrated with the same pipeline; they are quoted in parentheses in units of the last digit. The dependence on counting statistics was studied by drawing random subsets of the $10^{8}$ data sets, with five independent draws per level; because an annihilation almost never produces more than one DS-LOR (0.5\% of the DS-LORs come from annihilations that produce two), the events are statistically independent and such a subset is equivalent to a simulation with fewer annihilations.

\section{Results}\label{sec:results}

\subsection{Benchmark against GATE}\label{sec:verification}

\begin{figure*}[!t]
  \centering
  \includegraphics[width=0.9\textwidth]{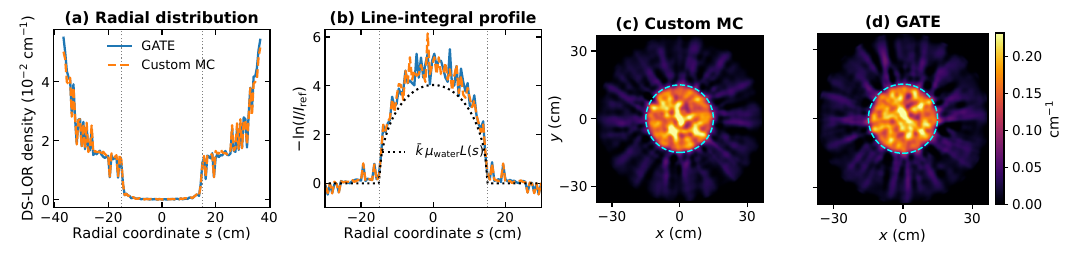}
  \caption{Benchmark of the custom Monte Carlo (MC) model against GATE for a water cylinder (radius 15~cm) with a central point source, at the same number of DS-LORs. (a)~Radial DS-LOR distribution. (b)~Line-integral profile; dotted black line: analytic line integral $\bar{k}\,\mu_{\mathrm{water}}L(s)$. Vertical dotted lines mark the cylinder edge. (c, d)~Reconstructed attenuation maps before calibration, on a common scale.}
  \label{fig:gate}
\end{figure*}

\begin{table}[!t]
  \centering
  \caption{GATE and custom Monte Carlo (MC) reconstructions of the water cylinder at matched statistics}
  \label{tab:gate}
  \footnotesize
  \setlength{\tabcolsep}{4pt}
  \begin{adjustbox}{max width=\columnwidth}
  \begin{tabular}{lrrr}
    \toprule
    \textbf{Metric} & \textbf{GATE} & \textbf{Custom MC} & \textbf{Reference} \\
    \midrule
    Mean $\mu$ in the cylinder [cm$^{-1}$] & 0.0997(11) & 0.0998(9) & 0.096 \\
    Pixel standard deviation [cm$^{-1}$] & 0.0247(12) & 0.0254(14) & -- \\
    Mean line integral, $|s| < 13.5$~cm & 4.03(5) & 4.01(6) & 3.381 \\
    DS-LORs with $|s| > 30$~cm [\%] & 58.4(1) & 52.1(1) & -- \\
    Edge blur FWHM [cm] & 2.88(16) & 2.73(15) & 2.49 \\
    NRMSE, field $r < 30$~cm & 0.375(11) & 0.357(12) & -- \\
    \bottomrule
  \end{tabular}
  \end{adjustbox}
  \par\vspace{2pt}
  \parbox{\columnwidth}{\footnotesize Reference: true value; for the edge blur, the noise-free reconstruction of the true phantom through the same processing chain.}
\end{table}

Fig.~\ref{fig:gate} and Table~\ref{tab:gate} compare the two simulations. For lines through the cylinder, the mean line integrals are 4.03(5) (GATE) and 4.01(6) (custom model), which agree within uncertainties, and the two profiles coincide within their fluctuations (Fig.~\ref{fig:gate}b). Both lie 19\% above the analytic line integral, because the unattenuated DS-LOR density increases toward the detector ring (Fig.~\ref{fig:gate}a), so that normalizing to the region outside the phantom overestimates the unattenuated level for central lines. The log-transformed sinograms show the same structure (Fig.~S3), and the edge blur agrees within uncertainties.

The mean $\mu$, the pixel standard deviation and the NRMSE of the reconstructed maps agree within 1.2 standard deviations. At the same total number of DS-LORs, GATE contains more near-tangential lines ($|s| > 30$~cm: 58\% against 52\%), from scattering between neighboring strips and from out-of-plane paths within the slice, which the 2D model does not include. The selection restricts GATE to near-transaxial paths. Without the axial-angle cut and the direct-path condition, the mean line integral of GATE is 4.25(3) ($4.8\times10^{5}$ DS-LORs), 6\% above the custom model, because oblique paths are longer (by 4.3\% on lines through the cylinder) than their transaxial projection. The 2D model therefore reproduces the near-transaxial GATE data; a full 3D model is required before noise and count requirements can be transferred to a real scanner.

\subsection{Linearity and quantitative recovery}\label{sec:recovery}

\begin{figure*}[!t]
  \centering
  \includegraphics[width=0.85\textwidth]{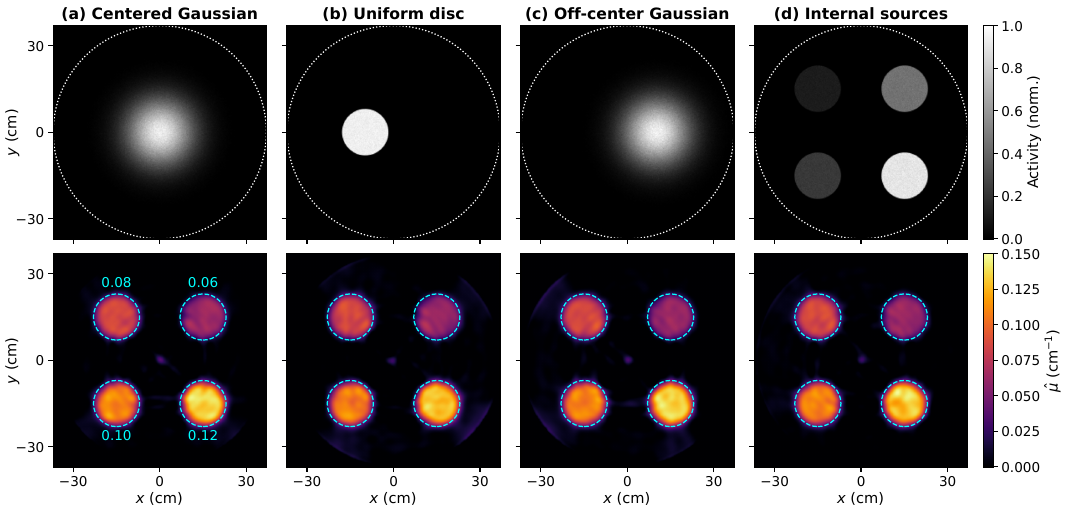}
  \caption{Simulated activity (top, each normalized to its maximum) and calibrated attenuation maps reconstructed from detector-scattered coincidences (bottom, common scale, smoothed with $\sigma = 1$~pixel for display) for the four activity distributions. Dashed circles: true insert boundaries, with $\mu_{511}$ in cm$^{-1}$ given in panel (a); dotted circles: inner radius of the detector ring.}
  \label{fig:maps}
\end{figure*}

\begin{table*}[!t]
  \centering
  \caption{Quantitative results for the four activity distributions}
  \label{tab:recovery}
  \footnotesize
  \setlength{\tabcolsep}{10pt}
  \begin{adjustbox}{max width=\textwidth}
  \begin{tabular}{lcccc}
    \toprule
    & \textbf{Centered Gaussian} & \textbf{Uniform disc} & \textbf{Off-center Gaussian} & \textbf{Internal sources} \\
    \midrule
    \multicolumn{5}{l}{\textit{Calibrated} $\hat{\mu}$ [cm$^{-1}$] \textit{(recovery} [\%]\textit{)}} \\
    \quad Adipose, $\mu_{511} = 0.06$~cm$^{-1}$ & 0.0559(5) (93.1) & 0.0547(4) (91.1) & 0.0546(5) (91.0) & 0.0550(5) (91.7) \\
    \quad Soft tissue, 0.08~cm$^{-1}$ & 0.0753(5) (94.1) & 0.0745(6) (93.1) & 0.0754(5) (94.2) & 0.0758(6) (94.7) \\
    \quad Water/muscle, 0.10~cm$^{-1}$ & 0.0951(6) (95.1) & 0.0935(6) (93.5) & 0.0952(6) (95.2) & 0.0946(7) (94.6) \\
    \quad Spongy bone, 0.12~cm$^{-1}$ & 0.1151(7) (95.9) & 0.1117(6) (93.1) & 0.1147(7) (95.6) & 0.1125(7) (93.7) \\
    \midrule
    Scaling factor $k$ & 1.4197(1) & 1.4199(1) & 1.4140(1) & 1.4005(1) \\
    Offset $b$ [cm$^{-1}$] & 0.0246(1) & 0.0283(1) & 0.0281(1) & 0.0279(1) \\
    \midrule
    $\mathrm{CNR_{air}}$ & 8.0--16.4 & 7.3--14.9 & 7.4--15.5 & 7.9--16.2 \\
    Edge blur FWHM [cm] & 2.98--3.22 & 2.98--3.12 & 3.03--3.20 & 3.00--3.21 \\
    NRMSE, object region & 0.302(2) & 0.301(2) & 0.302(2) & 0.299(2) \\
    \bottomrule
  \end{tabular}
  \end{adjustbox}
  \par\vspace{2pt}
  \parbox{0.82\textwidth}{\footnotesize Calibrated entries are written as $\hat{\mu}(\sigma)$~($R$): the number in the first parentheses is the standard deviation over 200 resamples in units of the last digit, e.g., 0.0559(5) means $0.0559 \pm 0.0005$~cm$^{-1}$; the number in the second parentheses is the recovery $R = 100\,\hat{\mu}/\mu_{511}$ in percent. Ranges are over the inserts. Object region: within $1.25\,r_{\text{insert}}$ of each insert center.}
\end{table*}

Fig.~\ref{fig:maps} shows the reconstructed maps. The four inserts are distinguishable from the background in every distribution, and the reconstructed (uncalibrated) ROI means increase linearly with the true attenuation coefficient ($r^2 > 0.998$ for each distribution; Fig.~S7 and Table~S1 for the centered Gaussian). The pixel standard deviation in the ROI also increases with attenuation, from 0.015 to 0.038~cm$^{-1}$ before calibration, because fewer detector-scattered photons are transmitted and the logarithm amplifies fluctuations in low-count bins.

Table~\ref{tab:recovery} lists the calibrated coefficients. For the three test distributions the recovery was 91.0\% to 95.6\%; for the same insert it differed by at most 2.5 percentage points between them, including the internal sources. The calibrated values lay 4\% to 9\% below the true values. This deviation is systematic, as the statistical uncertainties are below 1\%. Between the four distributions, the coefficient of variation was 0.6\% for $k$ ($1.414 \pm 0.009$) and 6.5\% for $b$ ($0.0272 \pm 0.0018$~cm$^{-1}$).

On the 12 insert values of the test distributions, the Pearson $R^2$ was 0.998. The bilinear calibration gave no improvement over a single empirical slope (root-mean-square error, RMSE, $0.0015$~cm$^{-1}$ and maximum relative error 2.7\% for both), and its two slopes differed by 1.9\%. The empirical slope (1.401) agreed within 1.4\% with the NIST-derived factor (1.420). The NIST-derived calibration, which needs no ground truth, had a larger RMSE ($0.0058$~cm$^{-1}$, maximum relative error 9.0\%): the empirical fits use the true $\mu_i$, and their intercept absorbs the partial-volume offset of the ROI (Table~S6).

\subsection{Role of the offset $b$ and origin of the residual bias}\label{sec:accuracy}

\begin{figure}[!t]
  \centering
  \includegraphics[width=0.88\columnwidth]{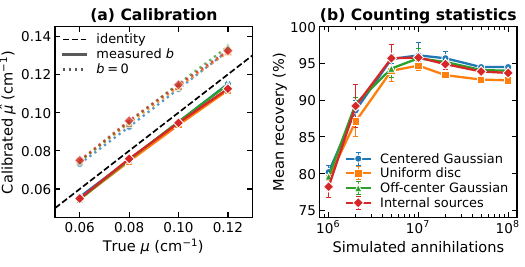}
  \caption{(a)~Calibrated $\hat{\mu}$ against true $\mu$ for the four activity distributions (colors as in (b)), with the measured offset $b$ (solid) and with $b = 0$ (dotted). (b)~Mean recovery over the four inserts against the number of simulated annihilations; error bars: standard deviation over five independent draws (the $10^{8}$ point uses the full sample).}
  \label{fig:quant}
\end{figure}

The two terms of Eq.~\eqref{eq:calibration} have distinct roles (Fig.~\ref{fig:quant}a). The factor $k$ determines the slope of the calibrated response. The offset $b$ removes the non-zero level that the reconstruction assigns to air and determines the intercept: omitting it leaves the slope unchanged but shifts every value upward by $b/k = 0.017$ to $0.020$~cm$^{-1}$, so that the mean recovery rises from 93.7\% to 116.6\%. Because the shift is additive, it distorts the tissue-to-tissue contrast. It is of the same magnitude as the difference between neighboring tissues, so both terms are required.

To test whether $b$ originates from the flat-field reference, $I_0$ was replaced by a source-dependent blank scan, simulated for each distribution with $10^{8}$ annihilations in which the phantom attenuates only the path from the source to $B$. The offset then decreased from $0.025$--$0.028$ to $0.0029$--$0.0033$~cm$^{-1}$, and without any offset the recovery was 94.5\% to 96.9\% for all tissues. More than 86\% of the offset therefore compensates for the flat-field reference.

\begin{figure*}[!t]
  \centering
  \includegraphics[width=0.7\textwidth]{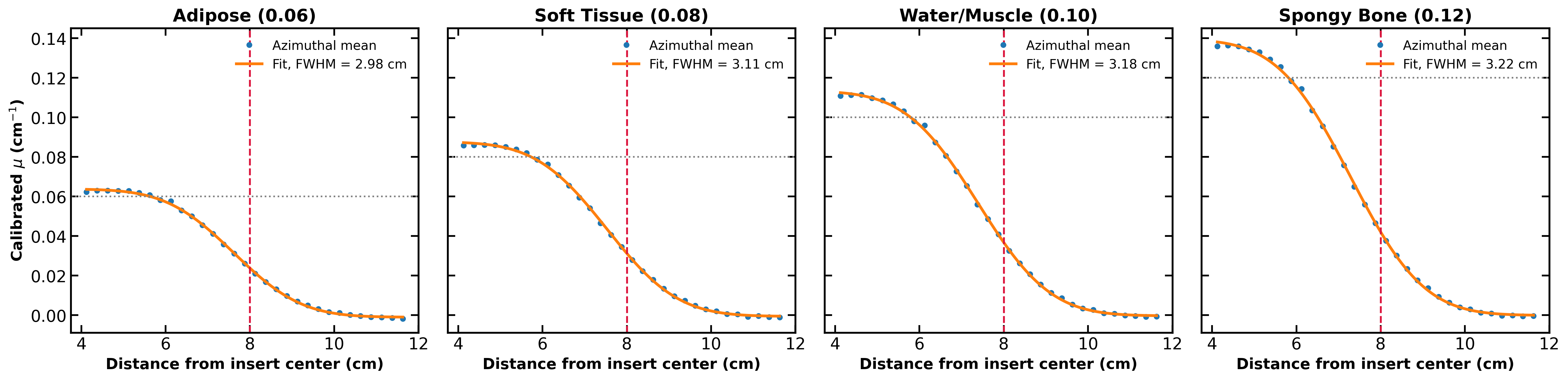}
  \caption{Edge-spread analysis for the centered Gaussian source: azimuthally averaged radial profiles of the calibrated map around each insert center (points) with the fitted edge-spread function (line). Vertical dashed line: true insert boundary (8~cm); horizontal dotted line: true $\mu$.}
  \label{fig:edge}
\end{figure*}

The residual bias in Table~\ref{tab:recovery} combines two effects (Fig.~\ref{fig:edge}, Table~S4). A noise-free reconstruction of the true phantom gives a partial-volume loss of 8.6\% in the ROI, with exact centers and edges within 0.1~cm of the true position. In the simulated data, the insert centers ($r < 0.5\,r_{\text{insert}}$) are instead overestimated by 3.7\% to 12.5\%, which partly offsets this loss, and the fitted edges lie 0.3 to 0.75~cm inside the true boundary. Neither effect is caused by counting noise, and the center overestimate persists with the source-dependent blank scan. The energy scaling accounts for 4.0 to 5.7 percentage points of this bias: DS-LORs through the insert centers require larger scattering angles and have lower energies, with a mean scaling factor of 1.46 to 1.49 instead of the global 1.40 to 1.42. The origin of the remaining overestimate (up to about 8 percentage points) and of the edge shift has not been identified; possible contributions are detector parallax and the smoothing of the counts before the logarithm.

\subsection{Image quality}\label{sec:image_quality}

All inserts were distinguishable from air ($\mathrm{CNR_{air}} \geq 7.3$). At the pixel level, neighboring tissues are not separated, because the calibrated pixel standard deviation in the ROIs (0.010 to 0.027~cm$^{-1}$) is of the same order as the difference between neighboring tissues (0.02~cm$^{-1}$). At the ROI level, they are separated, because the uncertainty of each ROI mean (0.0004 to 0.0007~cm$^{-1}$) is at most 4\% of these differences.

The edge blur was 2.98 to 3.22~cm. The noise-free reconstruction gives 2.87 to 2.88~cm, so the processing chain accounts for all but 0.1 to 0.35~cm of the blur, which are due to strip pitch, parallax and noise. Over the object region, the NRMSE was 0.299 to 0.302 and the SSIM 0.40 to 0.41; over the field, the SSIM was 0.29 to 0.31, limited by the noise in air (Table~S5). Varying the width of the sinogram filter by $\pm25\%$ changed the recovery by less than 5 percentage points (99.0\% to 89.8\%, against 94.5\% at baseline), as expected from the partial-volume effect; $k$ does not depend on the filter (Section~\mbox{S-VI}).

\subsection{Dependence on counting statistics}\label{sec:primaries}

Of the annihilations, 1.1\% (0.9\% for the internal sources) give an accepted DS-LOR. The mean recovery increases from 78\%--80\% at $10^{6}$ annihilations (0.9 to $1.1\times10^{4}$ DS-LORs) to 94.0\%--95.7\% at $5\times10^{6}$ and remains between 92.7\% and 96.1\% up to $10^{8}$ (Fig.~\ref{fig:quant}b, Table~S2), where it is limited by the systematic effects above and not by counting noise. The loss at low statistics is a bias of the logarithm: at $10^{6}$ annihilations, a sinogram bin through the object ($|s| < 20$~cm) contains on average 0.05 to 0.11 events (4 to 11 at $10^{8}$), and 13\% to 16\% of all bins and 28\% to 35\% of the bins at $10 < |s| < 20$~cm fall below the floor of $10^{-2}$ after smoothing, so the attenuation is underestimated. Among the levels tested, the recovery of all distributions is at least 92.7\% from $5\times10^{6}$ annihilations upward, or 4.5 to $5.5\times10^{4}$ accepted DS-LORs, in this geometry; at $2\times10^{6}$ it is 87.1\% to 89.5\%. The factor $k$ varies by less than 0.1\% between $10^{6}$ and $10^{8}$ annihilations, because it is obtained from the energy spectrum of at least $9\times10^{3}$ events; $b$ increases from 0.025--0.028 to 0.030--0.033~cm$^{-1}$ as the statistics are reduced, because near-empty bins also bias the projections outside the inserts.

\section{Discussion}\label{sec:discussion}

\subsection{Calibration and noise}\label{sec:disc_calibration}

Linearity between the reconstructed values and the true attenuation coefficients is the central requirement for using detector-scattered photons as a transmission-like measurement. The counts in each sinogram bin depend on the activity distribution, the attenuation of the primary path and the Klein--Nishina angular distribution, but these factors determine the illumination (photon flux at $B$) of each line and not the exponential attenuation along $BC$. The line integrals are therefore recovered up to a scale factor and an offset in the configurations studied.

The stability of $k$ reflects that of the scattered-energy spectrum, not a property of the reconstruction. A single factor is sufficient because the DS-LOR energies lie in the Compton-dominated regime, where the ratios $R(E)$ of bone and water differ by less than 0.01; the bilinear fit was included to test this argument and gave no improvement.

The noise is determined by the number of DS-LORs that cross the object: approximately 66\% of the accepted DS-LORs lie at $|s| > 30$~cm, and only about 15\% cross an insert (the remaining $\sim$19\% lie at $|s| \le 30$~cm but pass through air between the inserts). This low count density explains the increase of the noise with attenuation, the low-count bias, and the need for the sinogram smoothing of 1~cm, which limits the resolution to around 3.0~cm. A count-based statistical reconstruction, which avoids the logarithm of individual bins, is expected to reduce the bias. Pixel-level tissue separation is less critical for AC than for diagnostic imaging, because attenuation-correction factors are line integrals that average the map over all pixels along a line \cite{Zaidi2003}.

\subsection{Potential impact}\label{sec:impact}

Detector-scattered coincidences are recorded in every acquisition and are rejected as noise in standard PET imaging; identifying them for rejection requires the same information that defines a DS-LOR. Their use therefore adds no radiation dose, transmission source, hardware or scan time. Compared with CT-based AC, the energy extrapolation is shorter and needs no correction for a polyenergetic spectrum. The map is intrinsically co-registered with the emission data, so respiratory mismatch \cite{Osman2003, Pan2005} and misregistration between serial scans would not arise, which is relevant for repeated imaging in radiotheranostics \cite{Capala2021, SjogreenGleisner2022}. Unlike a deep-learning prediction, the map is measured; it contains the low-frequency information that dominates the correction factors and could serve as a consistency check or prior for such networks.

Detector-scattered coincidences may also be included in joint activity and attenuation estimation (DS-MLAA). Emission LORs determine attenuation only along lines that contain activity, and without TOF information the joint problem has a known cross-talk and scale ambiguity \cite{Nuyts1999, Defrise2012}. The paths $BC$ provide transmission-like measurements along lines that the emission data do not necessarily sample. In such a model, the source-dependent illumination would be part of the forward projection, so the heuristic reference $I_0$ and the offset $b$ would no longer be required. DS-MLAA is planned as the next step of this work.

\subsection{Limitations}\label{sec:limitations}

\textit{Object scatter and randoms} were excluded to isolate the physical transmission-like behavior of detector-scattered coincidences. In a physical scanner, object scatter is expected to add a low-frequency background in projection space that biases the reconstructed values and reduces contrast. Because plastic scintillators have limited energy resolution, its rejection will require additional criteria, such as the consistency between the $B$--$C$ distance and the time difference of the two interactions \cite{das_development_2024}, the hit topology and the deposited energies. To resolve the issue of randoms, we plan to implement delayed-time-window subtraction, which is standard in PET.

\textit{Photon flux at $B$.} The DS counts are not a pure transmission measurement: they also depend on the number of annihilation photons that reach $B$ and on the Klein--Nishina distribution at $B$. With a flat-field $I_0$, this appears here as a background level that $b$ removes, but it may become larger and less uniform for asymmetric activity distributions in patients, where a single offset corrects it only on average. We plan to replace $I_0$ by an analytical, source-dependent blank-scan model or to estimate the photon flux at $B$ within joint estimation of activity and attenuation from detector-scattered coincidences.

\textit{2D geometry and sensitivity.} Oblique trajectories are not modeled. A 3D acquisition retains them and is therefore expected to yield more DS-LORs per annihilation, a number that grows with the axial field of view \cite{Spencer2021}, but oblique scattering also broadens the axial response and admits more object scatter. In the present model, only around 1\% of the annihilations give an accepted DS-LOR, because the photon must interact in $B$ (around 20\% at normal incidence), scatter back across the field of view, escape $B$ and interact again in $C$. As the model is 2D, these count levels cannot be converted into injected activity or acquisition time. The results are specific to plastic scintillators: the DS fraction increases as the effective atomic number decreases, so LYSO or BGO would provide better energy discrimination but fewer DS events \cite{Knoll2010}.

\textit{Unmodeled physical effects.} An energy threshold on the deposits in $B$ and $C$ would reduce the number of accepted events, so the present counts are an upper estimate. Positron range and photon non-collinearity were not modeled; they change the position of $B$ relative to the annihilation point but not the line $BC$. The partner photon $A$ was not required; in measured data, detecting it would help to establish the time order of $B$ and $C$ and to reject randoms, at the cost of a lower event rate.

\section{Conclusion}\label{sec:conclusion}

This simulation study provides a proof of concept for attenuation map estimation from detector-scattered coincidences in plastic scintillator PET. Under idealized conditions, the reconstructed values are linearly related to the true attenuation coefficients ($r^2 > 0.998$), and a calibration with a NIST-derived scaling factor, obtained without ground truth, and an empirical background offset recovers 91.0\% to 95.6\% of the true values in the three test distributions, with an edge blur of 3.0 to 3.2~cm; a bilinear calibration gave no improvement. Replacing the flat-field reference by a source-dependent blank scan reduced the offset $b$ by more than 86\%, showing that $b$ mainly compensates for the heuristic choice of $I_0$. The next steps are a source-dependent blank-scan model, a per-LOR energy scaling, the separation of object scatter without Monte Carlo truth, a full 3D geometry, DS-MLAA, a comparison across scintillator materials, and validation on measured data. These steps are required before the method can be assessed for clinical CT-less attenuation correction.

\section*{Conflict of Interest}

The authors declare the following financial interests/personal relationships which may be considered as potential competing interests with the work reported in this paper: P.~Moskal is an inventor on granted patents related to this work (PL~227658, EP~3039453, and U.S. Patent~9,851,456). S.~Tiwari, P.~Moskal, S.~Sharma, and E.~{\L}.~St\k{e}pie\'n are inventors on pending patent applications related to this work, titled ``Generating attenuation map from detector-scattered coincidence events in positron emission tomography,'' filed by Jagiellonian University (Polish Patent Application No.~P.457524, filed Oct.~29, 2026; U.S. Patent Application No.~19/859,844, filed Nov.~2, 2026). All other authors declare that they have no known competing financial interests or personal relationships that could have influenced the work reported in this paper.

\bibliographystyle{IEEEtran}
\bibliography{trpms-bibliography-8p}

@IEEEtranBSTCTL{IEEEexample:BSTcontrol,
 CTLuse_forced_etal = "yes",
 CTLmax_names_forced_etal = "6",
 CTLnames_show_etal = "1",
 CTLdash_repeated_names = "no"
}

@article{Moskal2014,
 author = {Moskal, P. and Nied{\'z}wiecki, Sz. and Bednarski, T. and Czerwi{\'n}ski, E. and Kap{\l}on, {\L}. and Kubicz, E. and Moskal, I. and Pawlik-Nied{\'z}wiecka, M. and Sharma, N.G. and Silarski, M. and Zieli{\'n}ski, M. and Zo{\'n}, N. and Bia{\l}as, P. and Gajos, A. and Kochanowski, A. and Korcyl, G. and Kowal, J. and Kowalski, P. and Kozik, T. and Krzemie{\'n}, W. and Molenda, M. and Pa{\l}ka, M. and Raczy{\'n}ski, L. and Rudy, Z. and Salabura, P. and S{\l}omski, A. and Smyrski, J. and Strzelecki, A. and Wieczorek, A. and Wi{\'s}licki, W.},
 doi = {10.1016/j.nima.2014.07.052},
 issn = {0168-9002},
 journal = {Nuclear Instruments and Methods in Physics Research Section A: Accelerators, Spectrometers, Detectors and Associated Equipment},
 pages = {317--321},
 publisher = {Elsevier BV},
 title = {Test of a single module of the {J-PET} scanner based on plastic scintillators},
 volume = {764},
 year = {2014}
}

@article{Korcyl2018,
  author  = {Korcyl, G. and Bia{\l}as, P. and Curceanu, C. and Czerwi{\'n}ski, E. and Dulski, K. and Flak, B. and Gajos, A. and G{\l}owacz, B. and Gorgol, M. and Hiesmayr, B. C. and Jasi{\'n}ska, B. and Kacprzak, K. and Kajetanowicz, M. and Kisielewska, D. and Kozik, T. and Krawczyk, N. and Krzemie{\'n}, W. and Kubicz, E. and Mohammed, M. and Nied{\'z}wiecki, Sz. and Pa{\l}ka, M. and Pawlik-Nied{\'z}wiecka, M. and Raczy{\'n}ski, L. and Raj, J. and Rudy, Z. and Sharma, S. and Shivani and Shopa, R. Y. and Silarski, M. and Skurzok, M. and Wi{\'s}licki, W. and Zgardzi{\'n}ska, B. and Moskal, P.},
  title   = {Evaluation of Single-Chip, Real-Time Tomographic Data Processing on {FPGA} {SoC} Devices},
  journal = {IEEE Transactions on Medical Imaging},
  year    = {2018},
  volume  = {37},
  number  = {11},
  pages   = {2526--2535},
  doi     = {10.1109/TMI.2018.2837741}
}

@article{kacprzak_methodology_2026,
 author = {Kacprzak, Krzysztof and Beyene, Ermias and Choi{\'n}ski, Jaros{\l}aw and Chug, Neha and Curceanu, Catalina and Czerwi{\'n}ski, Eryk and Das, Manish and Hajduga, Jakub and Jalali, Sharareh and Kaplanoglu, Tevfik and Kap{\l}on, {\L}ukasz and Kasperska, Kamila and Khreptak, Aleksander and Korcyl, Grzegorz and Kozik, Tomasz and Kubat, Karol and Kundu, Sumit Kumar and Kumar, Deepak and Lisowski, Edward and Lisowski, Filip and M{\k{e}}drala-Sowa, Justyna and Moyo, Simbarashe and Mryka, Wiktor and Nied{\'z}wiecki, Szymon and Pandey, Anand and Pandey, Piyush and Parzych, Szymon and Porcelli, Alessio and Rachwa{\l}, Bart{\l}omiej and R{\"a}dler, Martin and Sharma, Sushil and Skurzok, Magdalena and Stolarz, Anna and Szumlak, Tomasz and Tanty, Pooja and Tayefi Ardebili, Keyvan and Tiwari, Satyam and Venadan, Anoop and St{\k{e}}pie{\'n}, Ewa and Moskal, Pawe{\l}},
 doi = {10.5604/01.3001.0055.6703},
 issn = {1895-9091},
 journal = {Bio-Algorithms and Med-Systems},
 publisher = {Index Copernicus},
 title = {Methodology for time and {TOT} calibration of a modular {J-PET} scanner with prompt gamma emitters {22Na} and {44Sc}},
 year = {2026},
 volume = {22},
 number = {1},
 pages = {36--55}
}

@article{moskal_prospects_2020,
 author = {Moskal, Pawe{\l} and St{\k{e}}pie{\'n}, Ewa {\L}.},
 doi = {10.1016/j.cpet.2020.06.009},
 issn = {1556-8598},
 journal = {PET Clinics},
 number = {4},
 pages = {439--452},
 publisher = {Elsevier BV},
 title = {Prospects and Clinical Perspectives of total-body {PET} Imaging Using Plastic Scintillators},
 volume = {15},
 year = {2020}
}

@article{das_development_2024,
 author = {Das, Manish and Bayerlein, Reimund and Sharma, Sushil and Parzych, Szymon and Nied{\'z}wiecki, Szymon and Badawi, Ramsey and Yitayew Beyene, Ermias and Chug, Neha and Curceanu, Catalina and Czerwi{\'n}ski, Eryk and Eliyan, Kavya Valsan and G{\l}owa, Bogus{\l}aw and Hubalewska-Dydejczyk, Alicja and Kacprzak, Krzysztof and Kaplanoglu, Tevfik and Kasperska, Kamila and Korcyl, Grzegorz and Khreptak, Aleksander and Kubat, Karol and Kumar, Deepak and Lisowski, Edward and Lisowski, Filip and M{\k{e}}drala-Sowa, Justyna and Moyo, Simbarashe and Mryka, Wiktor and Opali{\'n}ska, Marta and Pandey, Piyush and R{\"a}dler, Martin and Skurzok, Magdalena and Sowa-Staszczak, Anna and Spencer, Benjamin A. and Tanty, Pooja and Tayefi Ardebili, Keyvan and Kunimmal Venadan, Anoop and Perez del Rio, Elena and St{\k{e}}pie{\'n}, Ewa and Moskal, Pawe{\l}},
 doi = {10.5604/01.3001.0054.9362},
 issn = {1895-9091},
 journal = {Bio-Algorithms and Med-Systems},
 number = {1},
 pages = {101--110},
 publisher = {Index Copernicus},
 title = {Development of correction techniques for the {J-PET} scanner},
 volume = {20},
 year = {2024}
}

@article{moskal_simulating_2021,
 author = {Moskal, P and Kowalski, P and Shopa, R Y and Raczy{\'n}ski, L and Baran, J and Chug, N and Curceanu, C and Czerwi{\'n}ski, E and Dadgar, M and Dulski, K and Gajos, A and Hiesmayr, B C and Kacprzak, K and Kap{\l}on, {\L} and Kisielewska, D and Klimaszewski, K and Kopka, P and Korcyl, G and Krawczyk, N and Krzemie{\'n}, W and Kubicz, E and Nied{\'z}wiecki, Sz and Parzych, Sz and Raj, J and Sharma, S and Shivani, S and St{\k{e}}pie{\'n}, E and Tayefi, F and Wi{\'s}licki, W},
 doi = {10.1088/1361-6560/ac16bd},
 issn = {1361-6560},
 journal = {Physics in Medicine \& Biology},
 number = {17},
 pages = {175015},
 publisher = {IOP Publishing},
 title = {Simulating {NEMA} characteristics of the modular total-body {J-PET} scanner---an economic total-body {PET} from plastic scintillators},
 volume = {66},
 year = {2021}
}

@article{Moskal2016,
 author = {Moskal, P. and Alfs, D. and Bednarski, T. and Bia{\l}as, P. and Czerwi{\'n}ski, E. and Curceanu, C. and Gajos, A. and G{\l}owacz, B. and Gorgol, M. and Hiesmayr, B.C. and Jasi{\'n}ska, B. and Kami{\'n}ska, D. and Korcyl, G. and Kowalski, P. and Kozik, T. and Krzemie{\'n}, W. and Krawczyk, N. and Kubicz, E. and Mohammed, M. and Nied{\'z}wiecki, Sz. and Pawlik-Nied{\'z}wiecka, M. and Raczy{\'n}ski, L. and Rudy, Z. and Silarski, M. and Wieczorek, A. and Wi{\'s}licki, W. and Zieli{\'n}ski, M.},
 doi = {10.5506/aphyspolb.47.509},
 issn = {1509-5770},
 journal = {Acta Physica Polonica B},
 number = {2},
 pages = {509--535},
 publisher = {Jagiellonian University},
 title = {Potential of the {J-PET} Detector for Studies of Discrete Symmetries in Decays of Positronium Atom --- A Purely Leptonic System},
 volume = {47},
 year = {2016}
}

@article{Tiwari2025,
 author = {Tiwari, Satyam and Sharma, Sushil and Moskal, Pawe{\l}},
 doi = {10.5604/01.3001.0055.4655},
 issn = {1895-9091},
 journal = {Bio-Algorithms and Med-Systems},
 number = {Special issue (New Trends)},
 pages = {13--20},
 publisher = {Index Copernicus},
 title = {Feasibility Study of Using detector-scattered Photons for Attenuation Correction in {CT-less} {PET} Imaging},
 volume = {21},
 year = {2025}
}

@article{Moskal2021,
 author = {Moskal, Pawe{\l} and Dulski, Kamil and Chug, Neha and Curceanu, Catalina and Czerwi{\'n}ski, Eryk and Dadgar, Meysam and Gajewski, Jan and Gajos, Aleksander and Grudzie{\'n}, Grzegorz and Hiesmayr, Beatrix C. and Kacprzak, Krzysztof and Kap{\l}on, {\L}ukasz and Karimi, Hanieh and Klimaszewski, Konrad and Korcyl, Grzegorz and Kowalski, Pawe{\l} and Kozik, Tomasz and Krawczyk, Nikodem and Krzemie{\'n}, Wojciech and Kubicz, Ewelina and Ma{\l}czak, Piotr and Nied{\'z}wiecki, Szymon and Pawlik-Nied{\'z}wiecka, Monika and P{\k{e}}dziwiatr, Micha{\l} and Raczy{\'n}ski, Lech and Raj, Juhi and Ruci{\'n}ski, Antoni and Sharma, Sushil and Shivani and Shopa, Roman Y. and Silarski, Micha{\l} and Skurzok, Magdalena and St{\k{e}}pie{\'n}, Ewa {\L}. and Szczepanek, Monika and Tayefi, Faranak and Wi{\'s}licki, Wojciech},
 doi = {10.1126/sciadv.abh4394},
 issn = {2375-2548},
 journal = {Science Advances},
 number = {42},
 publisher = {American Association for the Advancement of Science (AAAS)},
 title = {Positronium imaging with the novel multiphoton {PET} scanner},
 volume = {7},
 year = {2021},
 pages = {eabh4394}
}

@article{Niedzwiecki2017,
 author = {Nied{\'z}wiecki, S. and Bia{\l}as, P. and Curceanu, C. and Czerwi{\'n}ski, E. and Dulski, K. and Gajos, A. and G{\l}owacz, B. and Gorgol, M. and Hiesmayr, B.C. and Jasi{\'n}ska, B. and Kap{\l}on, {\L}. and Kisielewska-Kami{\'n}ska, D. and Korcyl, G. and Kowalski, P. and Kozik, T. and Krawczyk, N. and Krzemie{\'n}, W. and Kubicz, E. and Mohammed, M. and Pawlik-Nied{\'z}wiecka, M. and Pa{\l}ka, M. and Raczy{\'n}ski, L. and Rudy, Z. and Sharma, N.G. and Sharma, S. and Shopa, R.Y. and Silarski, M. and Skurzok, M. and Wieczorek, A. and Wi{\'s}licki, W. and Zgardzi{\'n}ska, B. and Zieli{\'n}ski, M. and Moskal, P.},
 doi = {10.5506/aphyspolb.48.1567},
 issn = {1509-5770},
 journal = {Acta Physica Polonica B},
 number = {10},
 pages = {1567--1576},
 publisher = {Jagiellonian University},
 title = {{J-PET}: A New Technology for the Whole-body {PET} Imaging},
 volume = {48},
 year = {2017}
}

@article{Jan2004,
  author = {Jan, S and Santin, G and Strul, D and Staelens, S and Assi{\'e}, K and Autret, D and Avner, S and Barbier, R and Bardi{\`e}s, M and Bloomfield, P M and Brasse, D and Breton, V and Bruyndonckx, P and Buvat, I and Chatziioannou, A F and Choi, Y and Chung, Y H and Comtat, C and Donnarieix, D and Ferrer, L and Glick, S J and Groiselle, C J and Guez, D and Honore, P-F and Kerhoas-Cavata, S and Kirov, A S and Kohli, V and Koole, M and Krieguer, M and Laan, D J van der and Lamare, F and Largeron, G and Lartizien, C and Lazaro, D and Maas, M C and Maigne, L and Mayet, F and Melot, F and Merheb, C and Pennacchio, E and Perez, J and Pietrzyk, U and Rannou, F R and Rey, M and Schaart, D R and Schmidtlein, C R and Simon, L and Song, T Y and Vieira, J-M and Visvikis, D and Walle, R Van de and Wie{\"e}rs, E and Morel, C},
  title = {{GATE}: a simulation toolkit for {PET} and {SPECT}},
  journal = {Physics in Medicine and Biology},
  year = {2004},
  volume = {49},
  number = {19},
  pages = {4543-4561},
  doi = {10.1088/0031-9155/49/19/007},
}

@article{Jan2011,
 author = {Jan, S and Benoit, D and Becheva, E and Carlier, T and Cassol, F and Descourt, P and Frisson, T and Grevillot, L and Guigues, L and Maigne, L and Morel, C and Perrot, Y and Rehfeld, N and Sarrut, D and Schaart, D R and Stute, S and Pietrzyk, U and Visvikis, D and Zahra, N and Buvat, I},
 doi = {10.1088/0031-9155/56/4/001},
 issn = {1361-6560},
 journal = {Physics in Medicine and Biology},
 number = {4},
 pages = {881--901},
 publisher = {IOP Publishing},
 title = {{GATE V6}: a major enhancement of the {GATE} simulation platform enabling modelling of {CT} and radiotherapy},
 volume = {56},
 year = {2011}
}

@article{Nuyts1999,
 author = {Nuyts, J. and Dupont, P. and Stroobants, S. and Benninck, R. and Mortelmans, L. and Suetens, P.},
 doi = {10.1109/42.774167},
 issn = {0278-0062},
 journal = {IEEE Transactions on Medical Imaging},
 number = {5},
 pages = {393--403},
 publisher = {Institute of Electrical and Electronics Engineers (IEEE)},
 title = {Simultaneous maximum a posteriori reconstruction of attenuation and activity distributions from emission sinograms},
 volume = {18},
 year = {1999}
}

@article{Defrise2012,
 author = {Defrise, Michel and Rezaei, Ahmadreza and Nuyts, Johan},
 doi = {10.1088/0031-9155/57/4/885},
 issn = {1361-6560},
 journal = {Physics in Medicine and Biology},
 number = {4},
 pages = {885--899},
 publisher = {IOP Publishing},
 title = {Time-of-flight {PET} data determine the attenuation sinogram up to a constant},
 volume = {57},
 year = {2012}
}

@article{Blodgett2011,
 author = {Blodgett, Todd M. and Mehta, Ajeet S. and Mehta, Amar S. and Laymon, Charles M. and Carney, Jonathan and Townsend, David W.},
 doi = {10.1016/j.clinimag.2010.03.001},
 issn = {0899-7071},
 journal = {Clinical Imaging},
 number = {1},
 pages = {49--63},
 publisher = {Elsevier BV},
 title = {{PET/CT} artifacts},
 volume = {35},
 year = {2011}
}

@book{Knoll2010,
  author = {Knoll, Glenn F.},
  verified = {true},
  title = {Radiation Detection and Measurement},
  edition = {4th},
  publisher = {John Wiley \& Sons},
  address = {Hoboken, NJ},
  year = {2010}
}

@article{Compton1923,
 author = {Compton, Arthur H.},
 doi = {10.1103/physrev.21.483},
 issn = {0031-899X},
 journal = {Physical Review},
 number = {5},
 pages = {483--502},
 publisher = {American Physical Society (APS)},
 title = {A Quantum Theory of the Scattering of {X-rays} by Light Elements},
 volume = {21},
 year = {1923}
}

@book{Hubbell1995,
 publisher = {National Institute of Standards and Technology},
 author = {Hubbell, J H and Seltzer, S M},
 doi = {10.6028/nist.ir.5632},
 institution = {National Institute of Standards and Technology},
 title = {Tables of x-ray mass attenuation coefficients and mass energy-absorption
coefficients 1 keV to 20 MeV for elements Z = 1 to 92 and 48 additional
substances of dosimetry interest},
 year = {1995}
}

@article{Zaidi2003,
 author = {Zaidi, Habib and Hasegawa, Bruce},
 journal = {Journal of Nuclear Medicine},
 title = {Determination of the Attenuation Map in Emission Tomography},
 volume = {44},
 number = {2},
 pages = {291--315},
 year = {2003}
}

@article{Mehranian2015,
  author = {Mehranian, Abolfazl and Zaidi, Habib},
  title = {Joint Estimation of Activity and Attenuation in whole-body {TOF} {PET/MRI} Using Constrained {Gaussian} Mixture Models},
  journal = {IEEE Transactions on Medical Imaging},
  year = {2015},
  volume = {34},
  number = {9},
  pages = {1808-1821},
  doi = {10.1109/tmi.2015.2409157},
}

@article{Ladefoged2017,
 author = {Ladefoged, Claes N. and Law, Ian and Anazodo, Udunna and St. Lawrence, Keith and Izquierdo-Garcia, David and Catana, Ciprian and Burgos, Ninon and Cardoso, M. Jorge and Ourselin, Sebastien and Hutton, Brian and M{\'e}rida, In{\'e}s and Costes, Nicolas and Hammers, Alexander and Benoit, Didier and Holm, S{\o}ren and Juttukonda, Meher and An, Hongyu and Cabello, Jorge and Lukas, Mathias and Nekolla, Stephan and Ziegler, Sibylle and Fenchel, Matthias and Jakoby, Bjoern and Casey, Michael E. and Benzinger, Tammie and H{\o}jgaard, Liselotte and Hansen, Adam E. and Andersen, Flemming L.},
 doi = {10.1016/j.neuroimage.2016.12.010},
 issn = {1053-8119},
 journal = {NeuroImage},
 pages = {346--359},
 publisher = {Elsevier BV},
 title = {A multi-centre evaluation of eleven clinically feasible brain {PET/MRI} attenuation correction techniques using a large cohort of patients},
 volume = {147},
 year = {2017}
}

@article{Spencer2021,
 author = {Spencer, Benjamin A. and Berg, Eric and Schmall, Jeffrey P. and Omidvari, Negar and Leung, Edwin K. and Abdelhafez, Yasser G. and Tang, Songsong and Deng, Zilin and Dong, Yun and Lv, Yang and Bao, Jun and Liu, Weiping and Li, Hongdi and Jones, Terry and Badawi, Ramsey D. and Cherry, Simon R.},
 doi = {10.2967/jnumed.120.250597},
 issn = {2159-662X},
 journal = {Journal of Nuclear Medicine},
 number = {6},
 pages = {861--870},
 publisher = {Society of Nuclear Medicine},
 title = {Performance Evaluation of the {uEXPLORER} total-body {PET/CT} Scanner Based on {NEMA} {NU} 2-2018 with Additional Tests to Characterize {PET} Scanners with a Long Axial Field of View},
 volume = {62},
 year = {2021}
}

@article{Ahren2024,
 author = {Montgomery, Maria Elkj{\ae}r and Andersen, Flemming Littrup and Mathiasen, Ren{\'e} and Borgwardt, Lise and Andersen, Kim Francis and Ladefoged, Claes N{\o}hr},
 doi = {10.3390/diagnostics14242788},
 issn = {2075-4418},
 journal = {Diagnostics},
 number = {24},
 pages = {2788},
 publisher = {MDPI AG},
 title = {{CT-free} Attenuation Correction in Paediatric Long Axial field-of-view Positron Emission Tomography Using Synthetic {CT} from Emission Data},
 volume = {14},
 year = {2024}
}

@article{Rothfuss2025,
 author = {Sari, Hasan and Teimoorisichani, Mohammadreza and Viscione, Marco and Mingels, Clemens and Seifert, Robert and Shi, Kuangyu and Morris, Michael and Siegel, Eliot and Saboury, Babak and Pyka, Thomas and Rominger, Axel},
 doi = {10.2967/jnumed.124.268380},
 issn = {2159-662X},
 journal = {Journal of Nuclear Medicine},
 number = {6},
 pages = {967--972},
 publisher = {Society of Nuclear Medicine},
 title = {Feasibility of an ultra-low-dose {PET} Scan Protocol with {CT-based} and {LSO-TX--based} Attenuation Correction Using a long--axial-field-of-view {PET/CT} Scanner},
 volume = {66},
 year = {2025}
}

@article{Maldonado2020,
 author = {Li, Yusheng and Matej, Samuel and Karp, Joel S},
 doi = {10.1088/1361-6560/ab8d75},
 issn = {1361-6560},
 journal = {Physics in Medicine \& Biology},
 number = {23},
 pages = {235037},
 publisher = {IOP Publishing},
 title = {Practical joint reconstruction of activity and attenuation with autonomous scaling for time-of-flight {PET}},
 volume = {65},
 year = {2020}
}

@article{Xia2012,
 author = {Xia, Ting and Alessio, Adam M and De Man, Bruno and Manjeshwar, Ravindra and Asma, Evren and Kinahan, Paul E},
 doi = {10.1088/0031-9155/57/2/309},
 issn = {1361-6560},
 journal = {Physics in Medicine and Biology},
 number = {2},
 pages = {309--328},
 publisher = {IOP Publishing},
 title = {Ultra-low dose {CT} attenuation correction for {PET/CT}},
 volume = {57},
 year = {2012}
}

@article{Berker2016,
 author = {Berker, Yannick and Li, Yusheng},
 doi = {10.1118/1.4938264},
 issn = {2473-4209},
 journal = {Medical Physics},
 number = {2},
 pages = {807--832},
 publisher = {Wiley},
 title = {Attenuation correction in emission tomography using the emission data---A review},
 volume = {43},
 year = {2016}
}

@article{Ma2024,
 author = {Ma, Kevin C. and Mena, Esther and Lindenberg, Liza and Lay, Nathan S. and Eclarinal, Phillip and Citrin, Deborah E. and Pinto, Peter A. and Wood, Bradford J. and Dahut, William L. and Gulley, James L. and Madan, Ravi A. and Choyke, Peter L. and Turkbey, Ismail Baris and Harmon, Stephanie A.},
 doi = {10.18632/oncotarget.28583},
 issn = {1949-2553},
 journal = {Oncotarget},
 number = {1},
 pages = {288--300},
 publisher = {Impact Journals, LLC},
 title = {Deep learning-based whole-body {PSMA} {PET/CT} attenuation correction utilizing {Pix-2-Pix} {GAN}},
 volume = {15},
 year = {2024}
}

@article{Hu2024,
 author = {Li, Wenbo and Huang, Zhenxing and Chen, Zixiang and Jiang, Yongluo and Zhou, Chao and Zhang, Xu and Fan, Wei and Zhao, Yumo and Zhang, Lulu and Wan, Liwen and Yang, Yongfeng and Zheng, Hairong and Liang, Dong and Hu, Zhanli},
 doi = {10.1007/s00330-024-10647-1},
 issn = {1432-1084},
 journal = {European Radiology},
 number = {9},
 pages = {5578--5587},
 publisher = {Springer Science and Business Media LLC},
 title = {Learning {CT-free} attenuation-corrected total-body {PET} images through deep learning},
 volume = {34},
 year = {2024}
}

@article{Sanaat2024,
  author = {Lord, Mahsa Sobhi and Islamian, Jalil Pirayesh and Seyyedi, Negisa and Samimi, Rezvan and Farzanehfar, Saeed and Shahrbabki, Mahsa and Sheikhzadeh, Peyman},
  title = {Deep-learning-based Attenuation Correction for {68Ga-DOTATATE} Whole-body {PET} Imaging: A Dual-center Clinical Study},
  journal = {Molecular Imaging and Radionuclide Therapy},
  year = {2024},
  doi = {10.4274/mirt.galenos.2024.86422},
 volume = {33},
 number = {3},
 pages = {138--146}
}

@article{Rezaei2018,
 author = {Rezaei, Ahmadreza and Deroose, Christophe M. and Vahle, Thomas and Boada, Fernando and Nuyts, Johan},
 doi = {10.2967/jnumed.117.204156},
 issn = {2159-662X},
 journal = {Journal of Nuclear Medicine},
 number = {10},
 pages = {1630--1635},
 publisher = {Society of Nuclear Medicine},
 title = {Joint Reconstruction of Activity and Attenuation in time-of-flight {PET}: A Quantitative Analysis},
 volume = {59},
 year = {2018}
}

@article{Bai2003,
  author = {Bai, Chuanying and Shao, Ling and Da Silva, Angela J. and Zhao, Zuo},
  title = {A generalized model for the conversion from {CT} numbers to linear attenuation coefficients},
  journal = {IEEE Transactions on Nuclear Science},
  volume = {50},
  number = {5},
  pages = {1510--1515},
  year = {2003},
  doi = {10.1109/TNS.2003.817281}
}

@article{Carney1998,
  author = {Kinahan, Paul E. and Townsend, David W. and Beyer, Thomas and Sashin, Donald},
  title = {Attenuation correction for a combined {3D} {PET}/{CT} scanner},
  journal = {Medical Physics},
  volume = {25},
  number = {10},
  pages = {2046--2053},
  year = {1998},
  doi = {10.1118/1.598392}
}

@article{Carney2006,
  author = {Carney, Jonathan P. J. and Townsend, David W. and Rappoport, V. and Bendriem, Bernard},
  title = {Method for transforming {CT} images for attenuation correction in {PET}/{CT} imaging},
  journal = {Medical Physics},
  volume = {33},
  number = {4},
  pages = {976--983},
  year = {2006},
  doi = {10.1118/1.2174132}
}

@article{ICRP110,
 author = {{ICRP}},
  verified = {true},
 title = {Adult Reference Computational Phantoms. {ICRP} Publication 110},
 journal = {Annals of the ICRP},
 volume = {39},
 number = {2},
 pages = {1--166},
 year = {2009},
 doi = {10.1016/j.icrp.2009.09.001}
}

@ARTICLE{das_first_2026,
  author={Das, Manish and Sharma, Sushil and Yitayew Beyene, Ermias and Bilewicz, Aleksander and Choiński, Jarosław and Chug, Neha and Curceanu, Catalina and Czerwiński, Eryk and Valsan Eliyan, Kavya and Hajduga, Jakub and Jalali, Sharareh and Kacprzak, Krzysztof and Kaplanoglu, Tevfik and Kapłon, Łukasz and Kasperska, Kamila and Khreptak, Aleksander and Korcyl, Grzegorz and Kozik, Tomasz and Kubat, Karol and Kumar, Deepak and Kunimmal Venadan, Anoop and Lisowski, Edward and Lisowski, Filip and Medrala-Sowa, Justyna and Moyo, Simbarashe and Mryka, Wiktor and Niedźwiecki, Szymon and Pandey, Piyush and Parzych, Szymon and Porcelli, Alessio and Rachwal, Bartłomiej and Perez del Rio, Elena and Rädler, Martin and Rominger, Axel and Shi, Kuangyu and Skurzok, Magdalena and Stolarz, Anna and Szumlak, Tomasz and Tanty, Pooja and Tayefi Ardebili, Keyvan and Tiwari, Satyam and Walczak, Rafał and Stepien, Ewa Ł. and Moskal, Paweł},
  journal={IEEE Transactions on Radiation and Plasma Medical Sciences}, 
  title={First Positronium Imaging Using {$^{44}$Sc} With the {J-PET} Scanner: A Case Study on the {NEMA}-Image Quality Phantom}, 
  year={2026},
  volume={10},
  number={4},
  pages={593-602},
  doi={10.1109/TRPMS.2025.3621554}}

@article{Moskal2026,
  author  = {Moskal, Pawe{\l}},
  title   = {Quantum Entanglement Degree, Mean Positronium Lifetime, and the 3$\gamma$/2$\gamma$ Annihilation-Rate Ratio as Novel {PET} Biomarkers for Hypoxia -- Concept, Challenges, and Predictions},
  journal = {Bio-Algorithms and Med-Systems},
  year    = {2026},
  volume  = {22},
  number  = {1},
  pages   = {56--77},
  doi     = {10.5604/01.3001.0055.7461}
}

@article{Wang2004,
 author = {Wang, Zhou and Bovik, Alan C. and Sheikh, Hamid R. and Simoncelli, Eero P.},
 title = {Image quality assessment: from error visibility to structural similarity},
 journal = {IEEE Transactions on Image Processing},
 volume = {13},
 number = {4},
 pages = {600--612},
 year = {2004},
 doi = {10.1109/TIP.2003.819861}
}

@article{Huang2009,
  author = {Huang, Bingsheng and Law, Martin Wai-Ming and Khong, Pek-Lan},
  title = {Whole-body {PET/CT} scanning: estimation of radiation dose and cancer risk},
  journal = {Radiology},
  volume = {251},
  number = {1},
  pages = {166--174},
  year = {2009},
  doi = {10.1148/radiol.2511081300}
}

@article{Osman2003,
  author = {Osman, Medhat M. and Cohade, Christian and Nakamoto, Yuji and Wahl, Richard L.},
  title = {Respiratory motion artifacts on {PET} emission images obtained using {CT} attenuation correction on {PET-CT}},
  journal = {European Journal of Nuclear Medicine and Molecular Imaging},
  volume = {30},
  number = {4},
  pages = {603--606},
  year = {2003},
  doi = {10.1007/s00259-002-1024-x}
}

@article{Pan2005,
  author = {Pan, Tinsu and Mawlawi, Osama and Nehmeh, Sadek A. and Erdi, Yusuf E. and Luo, Dershan and Liu, Hui H. and Castillo, Richard and Mohan, Radhe and Liao, Zhongxing and Macapinlac, Homer A.},
  title = {Attenuation correction of {PET} images with respiration-averaged {CT} images in {PET/CT}},
  journal = {Journal of Nuclear Medicine},
  volume = {46},
  number = {9},
  pages = {1481--1487},
  year = {2005},
  pmid = {16157531},
}

@article{Capala2021,
 author = {Capala, Jacek and Graves, Stephen A. and Scott, Aaron and Sgouros, George and James, Sara St. and Zanzonico, Pat and Zimmerman, Brian E.},
 doi = {10.2967/jnumed.121.262749},
 issn = {2159-662X},
 journal = {Journal of Nuclear Medicine},
 number = {Supplement 3},
 pages = {3S--11S},
 publisher = {Society of Nuclear Medicine},
 title = {Dosimetry for Radiopharmaceutical Therapy: Current Practices and Commercial Resources},
 volume = {62},
 year = {2021}
}

@article{SjogreenGleisner2022,
 author = {{Sj\"{o}green Gleisner}, Katarina and Chouin, Nicolas and Gabina, Pablo Minguez and Cicone, Francesco and Gnesin, Silvano and Stokke, Caroline and Konijnenberg, Mark and Cremonesi, Marta and Verburg, Frederik A. and Bernhardt, Peter and Eberlein, Uta and Gear, Jonathan},
 doi = {10.1007/s00259-022-05727-7},
 issn = {1619-7089},
 journal = {European Journal of Nuclear Medicine and Molecular Imaging},
 number = {6},
 pages = {1778--1809},
 publisher = {Springer Science and Business Media LLC},
 title = {{EANM} dosimetry committee recommendations for dosimetry of $^{177}${Lu}-labelled somatostatin-receptor- and {PSMA-targeting} ligands},
 volume = {49},
 year = {2022}
}

@article{Sarrut2026,
 author = {Sarrut, David and others},
 doi = {10.1088/1361-6560/ae237b},
 journal = {Physics in Medicine and Biology},
 title = {{GATE 10} {Monte Carlo} particle transport simulation: {I}. {Development} and new features},
 volume = {71},
 number = {1},
 pages = {015042},
 year = {2026}
}

@article{Moskal2024brain, title={Positronium image of the human brain in vivo}, pages={eadp2840}, volume={10}, ISSN={2375-2548}, DOI={10.1126/sciadv.adp2840}, number={37}, journal={Science Advances}, publisher={American Association for the Advancement of Science (AAAS)}, author={Moskal, Paweł and Baran, Jakub and Bass, Steven and Choiński, Jarosław and Chug, Neha and Curceanu, Catalina and Czerwiński, Eryk and Dadgar, Meysam and Das, Manish and Dulski, Kamil and Eliyan, Kavya V. and Fronczewska, Katarzyna and Gajos, Aleksander and Kacprzak, Krzysztof and Kajetanowicz, Marcin and Kaplanoglu, Tevfik and Kapłon, Łukasz and Klimaszewski, Konrad and Kobylecka, Małgorzata and Korcyl, Grzegorz and Kozik, Tomasz and Krzemień, Wojciech and Kubat, Karol and Kumar, Deepak and Kunikowska, Jolanta and Mączewska, Joanna and Migdał, Wojciech and Moskal, Gabriel and Mryka, Wiktor and Niedźwiecki, Szymon and Parzych, Szymon and del Rio, Elena P. and Raczyński, Lech and Sharma, Sushil and Shivani, Shivani and Shopa, Roman Y. and Silarski, Michał and Skurzok, Magdalena and Tayefi, Faranak and Ardebili, Keyvan T. and Tanty, Pooja and Wiślicki, Wojciech and Królicki, Leszek and Stępień, Ewa Ł.}, year={2024} }

@article{Moskal2024vision, title={A vision to increase the availability of {PET} diagnostics in low- and medium-income countries by combining a low-cost modular {J-PET} tomograph with the {44Ti/44Sc} generator}, volume={20}, ISSN={1895-9091}, DOI={10.5604/01.3001.0054.9273}, journal={Bio-Algorithms and Med-Systems}, publisher={Index Copernicus}, author={Moskal, Paweł and Stępień, Ewa and Khreptak, Aleksander}, year={2024}, pages={55--62} }

\end{document}